\documentclass[journal]{IEEEtran}
\usepackage{amsmath}
\usepackage{amsfonts}
\usepackage{amssymb}
\usepackage{bbm}
\usepackage{graphicx}
\usepackage{textcomp}
\usepackage{multirow}
\usepackage[linesnumbered,ruled]{algorithm2e}
\usepackage[switch]{lineno} 
\usepackage{amsthm}
\usepackage{amsopn}
\usepackage{url}
\usepackage{epstopdf}
\usepackage{color}
\usepackage{bm}
\usepackage{verbatim}
\usepackage{enumerate}
\usepackage{comment}
\usepackage [short,nocomma]{optidef}
\usepackage{mathtools}
\usepackage{booktabs}
\usepackage[caption=false]{subfig}
\usepackage{array}
\usepackage{stfloats}
\def\BibTeX{{\rm B\kern-.05em{\sc i\kern-.025em b}\kern-.08em
		T\kern-.1667em\lower.7ex\hbox{E}\kern-.125emX}}
\usepackage{booktabs}
\usepackage{pifont}

\newtheorem{proposition}{Proposition}
\SetKwInput{KwInput}{Input}
\SetKwInput{KwOutput}{Output}

\usepackage{float}
\usepackage{placeins}

\usepackage{amsmath}
\usepackage{amsthm}

\newtheorem{theorem}{Theorem}
\newtheorem{lemma}[theorem]{Lemma}
\usepackage{threeparttable}
\usepackage{array}
\usepackage{multirow}
\usepackage{longtable}
\usepackage{rotating}

\ifCLASSINFOpdf
\else
\fi
\begin{document}
%

%
%
%
\title{REDS: Renewable Energy-Aware Distributed Scheduling with Battery Safety in LEO Networks}
\author{Yi Li, Tengjiao He, Junfei Zhan, Kwan-Wu Chin, Yizhou Luo
\thanks{
}
}
\maketitle

\begin{abstract}
%
%
Large-scale low-Earth-orbit (LEO) satellites are now being used to provide connectivity and computation services to ground users around the globe and other satellites.  A key concern when providing these services is depth of discharge (DoD), which harms their battery health and operational lifetime.
Henceforth, this paper outlines a novel {\em safe} multi-agent reinforcement learning approach called REDS, where it ensures solar-powered satellites do not overstress their battery in each time slot.  
We have verified its performance over real-world constellations with up to 10000 satellites, where we study its learning performance, robustness under different workload and energy conditions.  The results confirm that REDS is able to avoid DoD violation and unlike competing methods, do so using information available locally on each satellite.  
\end{abstract}
%
\IEEEpeerreviewmaketitle
\section{Introduction}
In recent years, the deployment of satellites into Low-Earth-orbit (LEO) has increased significantly.
To date, Starlink has more than 10,000 satellites in orbit, while Eutelsat OneWeb has over 600 satellites.
Their popularity is due to multiple reasons.  First, they are a key component of 6G networks, where they provide ubiquitous connectivity around the globe~\cite{9861699}.
Second, LEO satellite constellations are reshaping space networks from connectivity-centric relay systems into global computing service infrastructures \cite{11606283}.
This is because satellites also function as servers as they have onboard computing capabilities to execute tasks from terrestrial users and other satellites.
Such in-orbit processing is particularly valuable for latency-sensitive Earth-observation services, including disaster assessment and maritime monitoring \cite{11450484}.
%

\begin{figure}[!htbp]
    \centering
    \includegraphics[width=0.48 \textwidth]{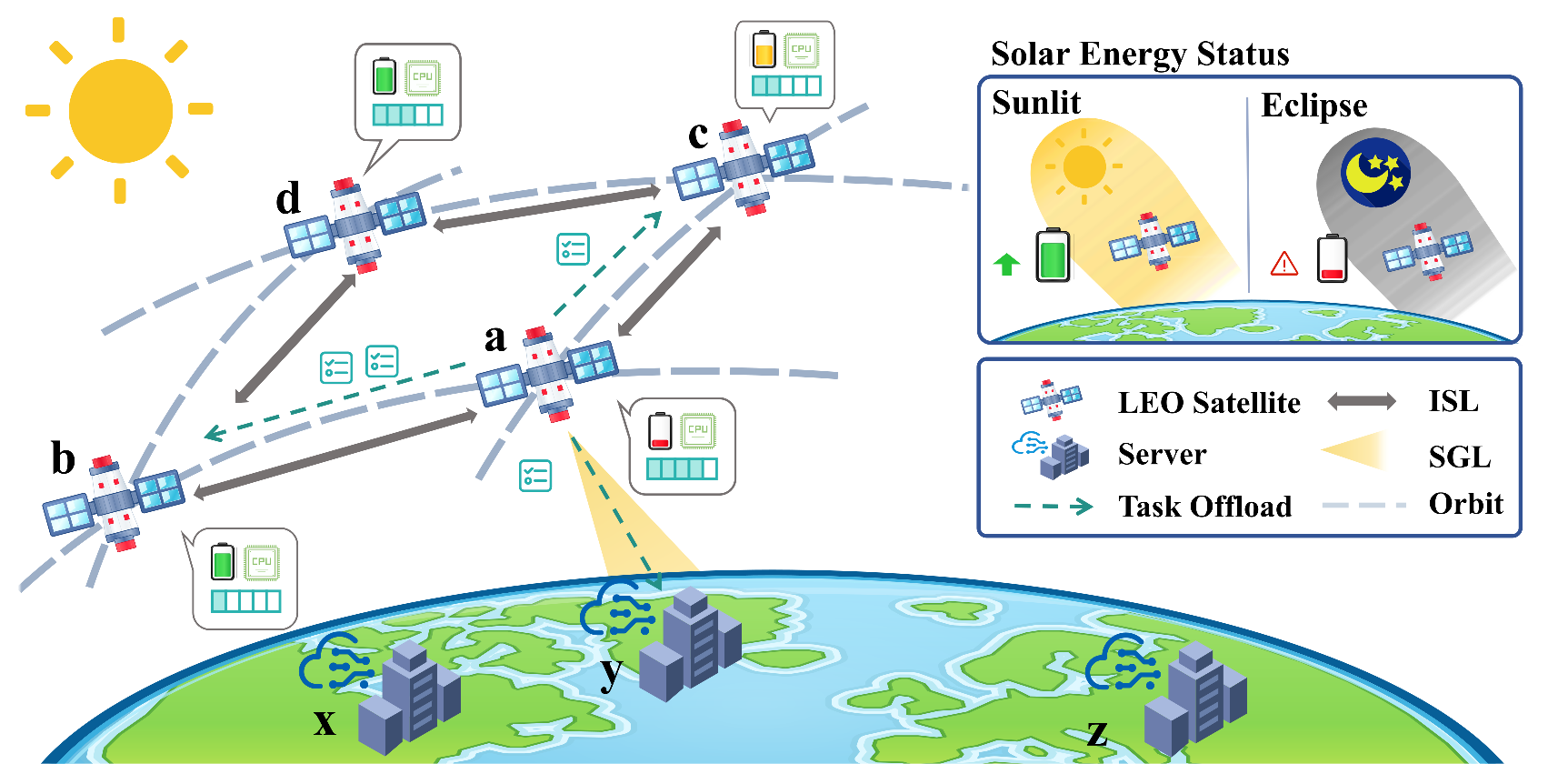} 
    \caption{
    An example LEO satellite computing system. 
    }
    \label{Example}
\end{figure}

%
%
To carry out tasks, a satellite must operate over a dynamic topology, where their relative position to neighboring satellites and ground servers varies over time \cite{11571207}.
To elaborate, consider Fig.~\ref{Example}, where we have satellite $a$ to $d$ and ground server $x$ to $z$.
Tasks arrive at satellite $a$ stochastically over time.
To process these tasks, satellite $a$ has three possible options:
(i) execute them locally,
(ii) offload them to neighboring satellites $b$ or $c$, or
(iii) offload them to ground server $y$.
Selecting an option is made difficult by the fact that satellite $a$ has a time-varying neighbor set.
%
%
%
Further, its on-board battery level is a function of its past harvested energy and number of executed tasks.  
%
%
Another consideration is the variations in solar energy availability.
This is because satellites harvest solar energy during sunlit periods.  Otherwise, they rely on their rechargeable battery during an eclipse~\cite{10415570}.  
In this respect, a key issue of concern is Depth of Discharge (DoD), which is defined as the fraction of a battery's maximum capacity that has been discharged. 
This issue is critical in satellite computing \cite{11587009} because there is a fundamental trade-off between maximizing immediate computational performance and preserving the long-term health of a satellite's battery, where a high DoD accelerates the chemical degradation and capacity of a battery.  This in turn affects the operational lifetime of a satellite.
%
%

%
%
%
%
%
%

%
To this end, this paper aims to design a solution that allows satellites to execute tasks by jointly considering their dynamic connectivity, time-varying solar energy availability, onboard resources, and critically, DoD.
%
%
The solution must address three major challenges.
\textbf{First,} stochastic task arrivals, orbital mobility, and intermittent solar generation jointly create a highly dynamic scheduling environment. 
%
%
%
\textbf{Second,} each satellite must ensure a slot-by-slot hard DoD battery safety between sunlit and eclipse periods. However, enforcing DoD constraint on a per-slot basis may leave insufficient energy during an upcoming eclipse. 
\textbf{Third,} each satellite must jointly determine the numbers of tasks processed locally and offloaded to neighbors and ground servers. These decisions have to consider task queue, link-capacity, computing, and energy constraints. Enumerating all possible combinations leads to a high dimension decision or action space.
%

%
Henceforth, the paper makes the following contributions: 
(i) it presents the first constrained Markov game formulation that aims to maximize the long-term average number of completed tasks in solar-powered LEO satellite networks subject to queue, communication and computing constraints, battery dynamics, and a hard per-slot DoD constraint,
%
%
(ii) it designs a solution based on the safe multi-agent reinforcement learning (MARL) framework, called renewable energy-aware distributed scheduling (REDS).  
%
REDS reserves battery energy for safe operation during upcoming eclipse periods.
%
%
It then determines the number of tasks scheduled for local execution, inter-satellite offloading, and ground offloading. By sequentially selecting feasible and safe scheduling decisions for each satellite, REDS avoids  exhaustively searching over a large number of possible scheduling combinations,
%
(iii) simulations based on realistic constellation show that REDS achieves task-completion performance comparable to a Lyapunov optimization based approach called LY-GRE.  A key advantage, however, unlike LY-GRE, REDS does not require satellites to exchange their current queue states before making a decision. 
Further, it is able to limit DoD in each time slot under different workload and energy conditions.
\section{Related works} \label{RW} 
In terms of task scheduling, to date, a few works such as~\cite{9978929} and~\cite{9894082} have respectively considered energy consumption and processing latency given a fixed satellite network.
Subsequent studies account for time-varying workloads and network conditions.
For example, Zhang et al.~\cite{10946217} design a reinforcement learning (RL) solution to jointly select early-exit and model partition points for cooperative satellite and aim to balance inference accuracy against task completion ratio.
The authors of~\cite{10629187, 10436113} design deep RL based solutions for slot-level task scheduling. 
These studies rely on global network information.
%
To this end, Zhang et al.~\cite{11464052} jointly optimize routing and computing through federated reinforcement learning to reduce end-to-end delays.
None of these works, however, consider solar-energy harvesting satellites and DoD.


%
Task scheduling studies in solar-powered satellite networks can be divided into energy-aware scheduling, DoD-oriented optimization, and slot-level battery-safety control.
As for energy-aware methods, Li et al.~\cite{10415570} aim to minimize battery usage under periodic illumination and uncertain satellite-ground channels. They design an online convex optimization method to coordinate onboard computation and downlink transmission.
Zhou et al.~\cite{10839465} develop a deep-learning framework to maximize the number of completed tasks under stochastic link and solar-panel failures.
DoD-oriented studies treat DoD as an optimization objective or a long-term constraint.
%
%
Liu et al.~\cite{10621268} propose a sunlight-aware scheduling framework that executes tasks locally, offloads them to neighboring satellites, or ground stations, aiming to minimize the maximum DoD subject to task deadline.
%
Wang et al.~\cite{11269865} formulate task scheduling and computing allocation as a repeated Stackelberg game under temperature and long-term average DoD constraints.
Zhong et al.~\cite{11366887} develop a Lyapunov-guided MARL approach to minimize the long-term average DoD under stochastic task arrivals and dynamic energy supply, but their queue evolution does not explicitly account for tasks received from neighboring satellites.
%
However, both DoD optimization objective and the long-term average constraint allow the DoD to exceed its limit in individual slots, potentially causing deep discharge and accelerating battery degradation.
Recent works have considered slot-level battery-safety control.
In~\cite{11587947}, the author develops a centralized workload placement controller that tracks eclipse states and solar generation to maintain the battery state of charge above a threshold in each slot through Lyapunov-based control.
Alhusenat et al.~\cite{11520902} also enforce a hard per-slot DoD limit of each battery cell on a satellite selected by a ground controller, where they design a Lyapunov-based solution that schedules battery-cell charging and discharging.
%
%
However, the former uses a centralized workload placement approach, whereas the latter focuses on resource and battery-cell management within a ground-selected satellite. Neither study considers collaborative task offloading among satellites and ground servers.
%

%
%

%
To conclude, prior studies do not jointly support distributed task scheduling under per-slot battery DoD safety guarantees in solar-powered satellite networks.
The task-scheduling methods in \cite{9978929}-\cite{11464052} 
do not consider solar energy evolution and DoD safety.   Although references \cite{10415570,10839465} consider solar-energy availability, they do not consider DoD. 
%
%
The DoD-aware heuristic method in \cite{10621268} and game-based method in \cite{11269865} rely on constellation-wide information for task scheduling, which becomes intractable in large scale networks.
%
Although Zhong et al.~\cite{11366887} support distributed binary task offloading, their method cannot capture concurrent integer task allocation, and does not reserve battery energy for future eclipse operation. 
The solution in~\cite{11587947} and \cite{11520902} make decisions in a centralized manner. 
%
To the best of our knowledge, no prior work has developed a distributed multi-satellite collaborative mechanism, supporting local observation-based queued task scheduling and hard per-slot battery safety through energy reservation for upcoming eclipse periods.

\section{\label{NM}Preliminaries}

\subsection{Network System}
We optimize over a planning horizon of discrete time slots, represented as a set $\mathcal{T}$; each slot is indexed by $t$ and has duration $\tau$ (in seconds).   
The set of LEO satellites is $\mathcal{S}$ and ground servers is $\mathcal{G}$.
The LEO satellites in $\mathcal{S}$, indexed by $s$, have a maximum computing frequency of $f_s^{\max}$ (in cycles/s) and a battery capacity of $E_s^{\max}$ (in J).   
The ground servers in $\mathcal{G}$, indexed by $g$, have no computing resource limitation.
Satellite $s$ receives computational tasks from ground terminals according to some stochastic process.
Let $K_s^t$ denote the number of tasks received by satellite $s$ during slot $t$. 
Each task is characterized by a tuple $(d,c)$, where $d$ (in bits) and $c$ (in CPU cycles) denote its input data size and computation workload, respectively.
Let $\upsilon^t$ denote the current coordinated universal time (UTC).
Based on the latest ephemeris, denoted as $\mathbf e_s^0$, available at the initial UTC $\upsilon^0$, the satellite orbit is propagated to $\upsilon^t$ to determine its position in each slot.
Note, $\upsilon^t=\upsilon^0+\tau t$.
%

%
The system includes two types of communication links: (i) inter-satellite links (ISLs), which connect LEO satellites, and (ii) satellite-ground links (SGLs), which connect LEO satellites to ground servers.
Due to satellite mobility, the active status of ISLs and SGLs vary over time.  
Specifically, let $V_{s,j}^t\in\{0,1\}$ indicate whether the ISL between satellites $s$ and $j$ is active in slot $t$ ($V_{s,j}^t=1$) or not ($V_{s,j}^t=0$).
%
Accordingly, the set of satellites directly connected to satellite $s$ through active ISLs in slot $t$ is denoted by $\mathcal{N}_s^t$, where $\mathcal{N}_s^t=\left\{j\in\mathcal{S}\setminus\{s\}\mid V_{s,j}^t=1\right\}$.
Next, we denote $W_{s,g}^{t}$ to indicate whether the SGL link between satellite $s$ and ground server $g$ can be established in slot $t$ ($W_{s,g}^t=1$) or not ($W_{s,g}^t=0$). 
Let $\theta_{s,g}^t$ denote the elevation angle between satellite $s$ and ground server $g$ in slot $t$.  
The SGL $(s,g)$ can be established only when the value of $\theta_{s,g}^t$ is no smaller than a given minimum elevation angle denoted as $\theta^{\min}$, i.e., $W_{s,g}^t=\mathbf{1}\!\left\{\theta_{s,g}^t\ge \theta^{\min}\right\}$.
Hence, the set of satellites that can access ground server $g$ in slot $t$ is given by $\mathcal{S}_g^t=\left\{s\in\mathcal{S}\mid W_{s,g}^t=1\right\}$.
\subsection{Communication Model} \label{Communication Model} 

\subsubsection{ISLs Model}
%
%

Each ISL is modeled as a free-space optical (FSO) link~\cite{10462050} with Gaussian beam propagation and pointing loss~\cite{4267802}.
Let $d_{s,j}^t$ denote the ephemeris-derived distance between satellites $s$ and $j$ in slot $t$.
Using far-field Gaussian beam approximation, the beam radius at satellite $j$ at slot $t$ is $w_{s,j}^t=\vartheta_s d_{s,j}^t$, where $\vartheta_s$ (in rad) denotes the $1/e^2$ beam divergence half-angle of the optical transmitter at satellite $s$.
Let $A_j$ (in m$^2$) denote the receive aperture area of the optical receiver at satellite $j$, and let $\epsilon_{s,j}^t$ (in rad) be the angular pointing error.
When the receiver aperture is sufficiently small relative to the beam footprint, i.e., $\sqrt{A_j/\pi}\ll w_{s,j}^t$, 
%
the effective optical channel gain of ISL $(s,j)$ in slot $t$ can be approximated as
\begin{equation}
\label{effective optical channel gain}
\begin{aligned}
H_{s,j}^t=
\eta_{s,j}^{\mathrm{FSO}}
\frac{2 A_j}{\pi\left(w_{s,j}^t\right)^2}
\exp\!\left(
-2\left(\frac{\epsilon_{s,j}^t}{\vartheta_s}\right)^2
\right), 
\end{aligned}
\end{equation}
where $\eta_{s,j}^{\mathrm{FSO}}\in(0,1]$ denotes the aggregate optical efficiency of the FSO ISL, accounting for transmitter and receiver optical losses.    The term $2A_j/(\pi(w_{s,j}^t)^2)$ characterizes the receiver aperture collection efficiency under beam divergence.  The last term characterizes pointing loss.

Next, we outline the ISL capacity based on the effective optical channel gain.
Let $P^{\mathrm{ISL}}$ (in W) and $B^{\mathrm{ISL}}$ (in Hz) denote the fixed optical transmit power and communication bandwidth, respectively.
%
%
%
%
%
The electrical-domain signal-to-noise ratio (SNR) of ISL $(s,j)$ at slot $t$ is given by
\begin{equation}
\gamma_{s,j}^t=
\frac{\varrho_j^{2}\left(H_{s,j}^t P^{\mathrm{ISL}}\right)^{2}}{\sigma_j^{2}}.
\end{equation}
where $\varrho_j$ (in A/W) is the photodetector responsivity at satellite $j$, and $\sigma_j^2$ (in $\mathrm{A}^2$) is the variance of the receiver thermal and shot noise.
Let $R_{s,j}^t$ (in bit/s) be the effective transmission rate over ISL $(s,j)$ in slot $t$, which is approximated by the Shannon capacity formula.  Hence, we have
\begin{equation}
R_{s,j}^t=
\begin{cases}
B^{\mathrm{ISL}}\log_{2}\!\left(1+\gamma_{s,j}^t\right),
& j\in\mathcal{N}_s^t,\\
0,
& j\notin\mathcal{N}_s^t,
\end{cases}
\end{equation}
where the value of $R_{s,j}^t$ is forced to zero when satellite $s$ cannot connect to satellite $j$ using ISL in slot $t$.
\subsubsection{SGLs Model}
%

The SGL channel is modeled using free-space propagation, with atmospheric attenuation and other link-budget losses captured by an aggregate loss factor~\cite{ITU_P525,ITU_P618}.
Let $d_{s,g}^t$ (in m) denote the slant range between satellite $s$ and ground server $g$ in slot $t$, and let $f^{\mathrm{SGL}}$ (in Hz) denote the carrier frequency.
The free-space path loss between satellite $s$ and ground server $g$ at slot $t$ is
\begin{equation}
L_{s,g}^{\mathrm{FSPL},t}=
\left(\frac{4\pi d_{s,g}^t f^{\mathrm{SGL}}}{c_0}\right)^2,
\end{equation}
where $c_0$ (in m/s) is the speed of light.
The overall SGL path loss is $L_{s,g}^{\mathrm{FSPL},t}\xi_{s,g}^{\mathrm{SGL},t}$,
where $\xi_{s,g}^{\mathrm{SGL},t}\ge 1$ denotes the aggregate loss factor that captures atmospheric attenuation and implementation losses.  The corresponding channel gain is given by
\begin{equation}
H_{s,g}^t=\frac{G_s^{\mathrm{tx}}G_g^{\mathrm{rx}}}{L_{s,g}^{\mathrm{FSPL},t}\xi_{s,g}^{\mathrm{SGL},t}}, 
\end{equation}
where $G_s^{\mathrm{tx}}$ and $G_g^{\mathrm{rx}}$ respectively denote the transmit and receive antenna gain of satellite $s$ and ground server $g$.

The transmit power and bandwidth allocated to each SGL are fixed, respectively set to  $P^{\mathrm{SGL}}$ (in W) and $B^{\mathrm{SGL}}$ (in Hz).
The SNR from satellite $s$ to ground server $g$ at slot $t$ is
\begin{equation}
\gamma_{s,g}^t=
\frac{P^{\mathrm{SGL}}H_{s,g}^t} {N_0B^{\mathrm{SGL}}},
\end{equation}
where $N_0$ (in W/Hz) is the noise power spectral density.
The effective transmission rate $R_{s,g}^t$ (in bit/s) from satellite $s$ to ground server $g$ at slot $t$ is given by
\begin{equation}
R_{s,g}^t=
\begin{cases}
B^{\mathrm{SGL}} \log_2\!\left(1+\gamma_{s,g}^t\right),
& s\in\mathcal{S}_g^t,\\
0,
& s\notin\mathcal{S}_g^t.
\end{cases}
\end{equation}

\subsection{Task Scheduling Model}
\label{Sec:TaskSchedulingModel}
Satellite $s$ has three task scheduling modes:
(i) local execution,
(ii) offload to a neighbor satellite $j\in\mathcal{N}_s^t$, and
(iii) offload to a ground server $g$ that satisfies $s\in \mathcal S_g^t$.
Next, we elaborate their details.  
\subsubsection{Local}
Denote $x_s^t \in \mathbb{Z}_{\ge 0}$ 
as the number of tasks scheduled for local execution at satellite $s$ in slot $t$. 
Let $f_s^t \in [0,f_{s}^{\max}]$ denote its allocated CPU frequency for local execution. 
Its total local computation workload cannot exceed its maximum computing capacity.
Formally, we have
\begin{equation}
\label{Cons: computing capacity 1}
    x_s^t c \le f_s^t\tau, \quad \forall s\in\mathcal S,\ t\in\mathcal T.
\end{equation}
%

\subsubsection{Offload (Satellite)}
Let $y_{s,j}^t \in \mathbb{Z}_{\ge 0}$ denote the number of tasks offloaded from satellite $s$ to neighboring satellite $j\in\mathcal N_s^t$ in slot $t$.
The transmitted data volume must not exceed ISL capacity.
Formally, we have
\begin{equation}
\label{Cons: ISL capacity}
    y_{s,j}^t d \le R_{s,j}^t\tau,
\quad \forall s\in\mathcal{S},\ t\in\mathcal{T}, \ j\in\mathcal{N}_s^t.
\end{equation}
%

\subsubsection{Offload (Ground Server)}
Let $z_{s,g}^t \in \mathbb{Z}_{\ge 0}$ denote the number of tasks offloaded from satellite $s$ to ground server $g$ in slot $t$.
Similarly, in terms of data volume, we have
\begin{equation}
\label{Cons: SGL capacity}
    z_{s,g}^t d \le R_{s,g}^t\tau,
\quad \forall g\in\mathcal{G},\ t\in\mathcal{T},\ s\in\mathcal{S}_g^t.
\end{equation}
\subsection{Task Queue Model}
Each satellite $s\in\mathcal S$ maintains a task queue, and schedules tasks using the first-in-first-out discipline.
Let $\mathcal Q_s^t$ denote the task queue of satellite $s$ at the beginning of slot $t$.  
It contains the tasks available for scheduling in slot $t$, including the tasks generated by ground terminals and the tasks offloaded from neighboring satellites in previous slots.
Tasks generated or offloaded to satellite $s$ during slot $t$ are admitted into the queue at the beginning of slot $t+1$ and can be scheduled from slot $t+1$.
%
%
Let $q_s^t=|\mathcal Q_s^t|$ denote the queue length, where $0\leq q_s^t\le Q_s^{\max}$.
Note, tasks are dropped if $q_s^t > Q_s^{\max}$.

%

We now consider queue evolution.   Let $I_s^t$ denote the total number of tasks scheduled from the queue of satellite $s$ in slot $t$, where we have
\begin{equation}
I_s^t
=
x_s^t
+
\sum_{j\in\mathcal{N}_s^t}y_{s,j}^t
+
\sum_{g:\,s\in\mathcal S_g^t}z_{s,g}^t.
\end{equation}
The number of scheduled tasks cannot exceed the number of available queued tasks.  Formally, we have
\begin{equation}
\label{Cons: Queue Scheduling}
I_s^t
\le
q_s^t,
\quad \forall s\in\mathcal S,\ t\in\mathcal T.
\end{equation}
The queue length of satellite $s\in\mathcal S$ evolves as
\begin{equation}
\label{Eq:queue_evolution}
q_s^{t+1}
=
\min\left\{
Q_s^{\max},
q_s^t
-
I_s^t
+
K_s^t
+
\sum_{i:\,s\in\mathcal N_i^t}y_{i,s}^t
\right\}.
\end{equation}
\subsection{Energy Model}
\label{Sec:energy_model}
Each satellite $s\in\mathcal S$ harvests solar energy.
Specifically, let $\rho_s^t\in[0,1]$ denote the fraction of time that satellite $s$ is illuminated in slot $t$.
%
%
Let $P_s^t$ (in W) denote the effective solar harvesting power of satellite $s$ in slot $t$ under illumination.  The amount of solar energy arrival to satellite $s$ in slot $t$ is $E_s^t =\rho_s^t P_s^t\tau$.
%
%
%
Let $b_s^t$ (in J) denote the battery energy level of satellite $s$ at the beginning of slot $t$, where $0\le b_s^t\le E_s^{\max}$.
Let $\omega_s^t$ (in J) denote the amount of solar energy actually stored in the battery of satellite $s$ in slot $t$.
Due to the finite battery capacity, the stored solar energy is limited by both the available solar energy and the remaining battery capacity. Thus, we have
\begin{equation}
\label{Eq:stored_solar_energy}
\omega_s^t
=
\min\left\{
E_s^t,
E_s^{\max}-b_s^t
\right\}.
\end{equation}
%

For satellite $s$ in time slot $t$, its energy consumption, denoted as $\Phi_{s}^{t}$ (in J), is due to three factors~\cite{10623400}: (i) local computation, (ii) transmission to neighboring satellites and ground servers, (iii) baseline onboard power, denoted as $P_{s}^{\mathrm{base}}$ (in W).  
%
%
%
%
Formally, for each satellite $s\in\mathcal{S}$, we have
\begin{equation}
\label{EnergyCost}
\begin{aligned}
\Phi_s^{t}
=&\
x_s^t \kappa_s (f_s^t)^2  c +
\sum_{j\in\mathcal N_s^t}
P^{\mathrm{ISL}}
\frac{y_{s,j}^t d}{R_{s,j}^t} \\
&+
\sum_{g:\,s\in\mathcal S_g^t}
P^{\mathrm{SGL}}
\frac{z_{s,g}^t d}{R_{s,g}^t}+
P_s^{\mathrm{base}}\tau,
\end{aligned}
\end{equation}
where the first term indicates the energy consumption of local computation, and $\kappa_s$ is the effective switched capacitance coefficient of satellite $s$.
The second and third terms record the energy consumption of transmitting tasks to neighboring satellites and ground servers, respectively.  
The last term is the baseline onboard energy consumption at satellite $s$.
As mentioned, a key constraint is DoD.  
Let $\delta_{s}^{t}$ be the DoD of satellite $s$ at the end of slot $t$, where we have 
\begin{equation}
\label{DoD}
    \delta_s^t=\frac{E_s^{\max}-(b_{s}^{t}+\omega_{s}^{t}-\Phi_{s}^{t})}{E_s^{\max}},
\end{equation}
where the expression $b_{s}^{t}+\omega_{s}^{t}-\Phi_{s}^{t}$ means the energy level after the battery of satellite $s$ discharges.  
Let $\delta_s^{\max}$ be the maximum allowable DoD of satellite $s$.
To ensure slot-by-slot battery safety, we have
\begin{equation}
\label{ES}
\delta_s^t \le \delta_s^{\max},
\quad \forall s\in\mathcal{S},\ t\in\mathcal{T}.
\end{equation}
%
The battery state of satellite $s$ evolves as follows:
\begin{equation}
\label{Eq:battery_evolution}
b_s^{t+1}
=
b_s^t+\omega_s^t-\Phi_s^t.
\end{equation}
\section{Problem Formulation} \label{Sec:PF}
%
%
Our objective is to maximize the long-term task completion performance of the LEO satellite constellation while satisfying the battery DoD constraint of each satellite in each slot.
Specifically, let $u^t$ denote the total number of completed tasks in slot $t$, including tasks completed through local execution and tasks offloaded to ground servers.
Tasks offloaded to neighboring satellites are not counted as completed in the current slot because they become available at the destination satellite from slot $t+1$.
Hence, we have
\begin{equation}
\label{TC}
u^t=\sum_{s\in\mathcal S}x_s^t+\sum_{s\in\mathcal S}\sum_{g\in\mathcal G}z_{s,g}^t.
\end{equation}
%
According to Eq.~\eqref{DoD}, the battery safety constraint~\eqref{ES} can be written as
\begin{equation}
\label{ES1}
   b_{s}^{t}+\omega_{s}^{t}-\Phi_{s}^{t} \ge (1-\delta_s^{\max})E_{s}^{\max},
\quad \forall s\in\mathcal{S},\ t\in\mathcal{T}.
\end{equation}
%


\subsection{Constrained Markov Game} 
%
 
We model our problem as a constrained Markov game with battery-safety constraints, which is represented by a tuple
$\left<\mathcal S,\mathcal L,\mathcal A,\mathcal P,\mathcal U,
\mathcal C,
\gamma 
\right>$, where
    %
    $\mathcal S$ is the set of satellite agents,
    $\mathcal{L}$ is the state space,
    $\mathcal A$ is the joint action space of all satellites,
    $\mathcal{P}$ is the state transition probability,
    $\mathcal U$ is the reward function,
    $\mathcal C$ is the cost function,
    %
    $\gamma\in [0,1)$ is the discount factor.
%
We now explain each component as follows. 
\subsubsection{State}
Let $\mathbf{\ell}^t\in\mathcal{L}$ denote the state of the system in slot $t$.  
It records: (i) the queue length of each satellite, (ii) the energy level of each satellite, (iii)  the amount of stored solar energy of each satellite, 
(iv) transmission rate of each ISL, (v) transmission rate of each SGL, and (vi) the current UTC.  
Formally, 
%
\begin{equation}
\mathbf{\ell}^t= \left(
\{q_s^t,b_s^t,\omega_s^t\}_{s\in\mathcal S},
\{R_{s,j}^t\}_{s\in\mathcal S,j\in\mathcal S\setminus\{s\}},
\{R_{s,g}^t\}_{s\in\mathcal S,g\in\mathcal G},\upsilon^t
\right).
\end{equation}

\subsubsection{Action}
Let $\mathcal A_s$ denote the action space of satellite $s$, where the joint action space is $\mathcal A=\prod_{s\in\mathcal S}\mathcal A_s$.
We denote $\mathbf a_s^t\in\mathcal A_s$ as an action of satellite $s$ in slot $t$, where it includes the number of tasks that it executes locally, forwards to neighboring satellites, and offloads to ground servers.
Mathematically, we have
\begin{equation}
\mathbf a_s^t =
\left(x_s^t,
\{y_{s,j}^t\}_{j\in\mathcal N_s^t},
\{z_{s,g}^t\}_{g: s\in\mathcal S_g}
\right).
\end{equation} 
The joint action in slot $t$ is $\mathbf a^t=(\mathbf a_s^t)_{s\in\mathcal S}\in\mathcal A$.

We omit the CPU frequency of a satellite in the action space.  
According to constraint~\eqref{Cons: computing capacity 1}, the minimum CPU frequency required to complete $x_s^t$ tasks locally at satellite $s$ in slot $t$ is $x_s^t c/\tau$.  
For a given $x_s^t$, using a CPU frequency higher than $x_s^t c/\tau$ does not increase the number of locally completed tasks but increases the computation energy consumption.
Therefore, the CPU frequency is set to its minimum feasible value $x_s^t c/\tau$.
%
%
Combining constraint~\eqref{Cons: computing capacity 1} and $f_s^t\le f_s^{\max}$, any feasible $x_s^t$ satisfies $0\leq \frac{x_s^t c}{\tau}\leq f_s^{\max}$.
Substituting $f_s^t=x_s^t c/\tau$ into Eq.~\eqref{EnergyCost}, the corresponding energy consumption is $\kappa_s c^3(x_s^t)^3/\tau^2$.
%
%

%
\subsubsection{State Transition}
The state transition probability function of the system is given by $\mathcal P: \mathcal L\times\mathcal A\rightarrow \Delta(\mathcal L)$, where $\Delta(\mathcal L)$ denotes the set of probability distributions over the global state space $\mathcal L$.
Given the current global state $\mathbf{\ell}^t$ and joint action $\mathbf a^t$, the probability of transitioning to the next state $\mathbf{\ell}^{t+1}$ is given by $\mathcal P\left(\mathbf{\ell}^{t+1}\mid \mathbf{\ell}^t, {\mathbf a}^t\right)$.
Specifically, the queue and battery evolve according to Eq.~\eqref{Eq:queue_evolution} and \eqref{Eq:battery_evolution}, respectively.  The UTC deterministically evolves as $\upsilon^{t+1}=\upsilon^t+\tau$.  The orbital geometry is propagated to the next UTC using $\mathbf e_s^0$.
Link rates are determined by the orbital geometry and factors such as pointing losses, which are independent of time.

\subsubsection{Reward}
Let $\mathcal U:\mathcal L\times\mathcal A\rightarrow\mathbb R_{\geq 0}$ denote the reward function of all satellites.
Under the global state $\mathbf{\ell}^t$ and joint action $\mathbf a^t$, the reward is measured by the total number of completed tasks across the constellation, we thus have 
\begin{equation}
\mathcal U (\mathbf{\ell}^t,\mathbf a^t) = u^t.
\end{equation}

\subsubsection{Cost}
For each satellite $s\in\mathcal S$, let $\mathcal C_s:\mathcal L\times\mathcal A\rightarrow\mathbb R_{\geq0}$ denote its battery-safety cost function. 
The battery-safety cost of satellite $s$ is characterized by its DoD given in Eq.~\eqref{DoD}.
Formally, we have
\begin{equation}
\mathcal C_s(\mathbf \ell^t,\mathbf a_s^t)=\delta_s^t.
\end{equation}

The above constrained Markov game provides a centralized formulation of our scheduling problem, where the reward function $\mathcal U (\mathbf{\ell}^t,\mathbf a^t)$ is shared by all satellite agents.
However, due to link connectivity, each satellite cannot access the global state when making decisions.
Instead, the environment is partially observable, and the information available to a satellite agent forms its observation.
We denote $\mathcal O_s$ as the observation space of satellite $s$,  and denote $\mathbf o_s^t\in\mathcal O_s$ as its observation in slot $t$.
Let $\mathcal Z_s:\mathcal L\rightarrow\mathcal O_s$ denote the mapping that extracts this locally available information from the global state.
Then we have $\mathbf o_s^t=\mathcal Z_s(\mathbf{\ell}^t)$.
The observation of satellite $s$ contains its queue length, battery state, energy stored during slot $t$, transmission rate of its active ISLs and SGLs. 
Formally, 
\begin{equation}
\mathbf o_s^t =\left(
q_s^t, b_s^t, \omega_s^t,
\{R_{s,j}^t\}_{j\in\mathcal N_s^t},
\{R_{s,g}^t\}_{g:\,s\in\mathcal S_g^t}
\right).
\end{equation}
Moreover, since each satellite makes decision based on its observation, we have 
$\mathcal C_s(\mathbf \ell^t,\mathbf a_s^t)$=
$\mathcal C_s(Z_s(\mathbf{\ell}^t),\mathbf a_s^t)$=
$\mathcal C_s(\mathbf o_s^t,\mathbf a_s^t)$.

\subsection{Safe Policy Optimization}
Given the constrained Markov game, our goal is to learn a decentralized joint policy that maximizes the expected long-term return of the constellation while ensuring battery safety of each satellite in each slot.
%
For satellite $s\in\mathcal S$, let $\pi_s$ denote its local policy, under which $a_s^t \sim \pi_s (\cdot \mid o_s^t)$.
The joint policy of all satellites is then given by $\pi=\{\pi_s\}_{s\in\mathcal S}$
Accordingly, the safe policy optimization problem is formulated as
\begin{equation*}
\begin{aligned}
\textbf{P1:}\quad
\pi^{\star}
\in\arg\max_{\pi}
\quad&
J(\pi)=
\mathbb E_{\pi}
\left[
\sum_{t=0}^{|\mathcal T|-1}
\gamma^t\mathcal U(\mathbf{\ell}^t,\mathbf a^t)
\right]
\\
\mathrm{s.t.}\quad&
\mathcal C_s(\mathbf o_s^t,\mathbf a_s^t)
\leq\delta_s^{\max},
\quad \forall s\in\mathcal S,\ t\in\mathcal T.
\end{aligned}
\end{equation*}
%
%

%
%
%
%
%

\section{Proposed Safe MARL Framework}\label{Sec:SOL}
%
%
%

%
We propose a renewable energy-aware distributed scheduling (REDS) method for distributed satellite task scheduling under hard battery safety constraints.
It consists of three key phases: 
{\em Energy Reservation}, 
{\em Autoregressive Action Generation}, 
and {\em CTDE-Based Policy Learning}.
In each slot, {\em Energy Reservation} predicts future illumination states from satellite ephemerides and UTC time.  
It computes the battery reserve required to sustain baseline operation throughout the upcoming eclipse.
Next, given this reserve, {\em Autoregressive Action Generation} sequentially generates a feasible and battery-safe scheduling action using masks derived from the queue, communication, computing, and energy constraints.
Finally, the {\em CTDE-Based Policy Learning} employs MAPPO to learn coordinated decentralized policies during centralized training. 
During execution, each satellite applies its learned policy using only local information.
The first two phases are executed by each satellite in every slot, whereas the third is performed only during centralized training.
Next, we present the detail of each phase.

%

%
%
%


\subsection{Energy Reservation}
\label{Sec: Energy Reservation}
%
%

We first predict the illumination state of each satellite over the considered horizon using its ephemeris and the current UTC.
Let $\widehat{\rho}_s^t\in\{0,1\}$ denote the predicted illumination state of satellite $s$ in slot $t$. 
To avoid overestimation, we set $\widehat{\rho}_s^t=1$ only if satellite $s$ is predicted to remain illuminated throughout slot $t$; otherwise, $\widehat{\rho}_s^t=0$.
%
Then, we have $\widehat{\rho}_s^t\leq\rho_s^t$.
The predicted available solar energy for satellite $s$ in slot $t$ is therefore $\widehat{E}_s^t=\widehat{\rho}_s^tP_s^t\tau$, which satisfies $\widehat{E}_s^t\leq E_s^t$.

Next, we compute the minimum battery reserve required for each satellite starting from the end of the horizon.
Specifically, let $L_s^t$ (in J) denote the minimum battery level required by satellite $s$ for safe baseline operation from slot $t$ to the end of the horizon.
%
At the end of the horizon, the minimum required battery level is imposed by the maximum DoD constraint in~\eqref{ES1}, i.e., $L_s^{|\mathcal T|}=(1-\delta_s^{\max})E_s^{\max}$.
Starting from $L_s^{|\mathcal T|}$, the minimum required battery level for satellite $s$ in the preceding slots is computed backward as
\begin{equation}
\label{Eq: recursive energy reservation}
L_s^t=
\max\left\{L_s^{|\mathcal T|},
L_s^{t+1}+P_s^{\mathrm{base}}\tau-
\widehat{E}_s^t
\right\}.
\end{equation}
%
Here, the first term enforces battery safety throughout the horizon.
The second term ensures safe baseline operation in slot $t$ and reserves the minimum battery energy required for slot $t+1$.
We assume that the initial battery level of each satellite is sufficient for baseline operation over a horizon, i.e., $b_s^0\geq L_s^0$.
%
%
Further, we assume that a fully charged battery can support baseline operation in slot $t$ while retaining sufficient energy for safe operation in the next slot, i.e., $L_s^{t+1}+P_s^{\mathrm{base}}\tau \leq E_s^{\max}$.

Given $L_s^{t+1}$, an action of satellite $s$ in slot $t$ is safe if
\begin{equation}
\label{Cons: recursive battery safety}
b_s^t+\omega_s^t-\Phi_s^t\geq L_s^{t+1}, \qquad
\forall s\in\mathcal S,\quad t\in\mathcal T.
\end{equation}
By Eq.~\eqref{Eq:battery_evolution}, any action satisfying constraint~\eqref{Cons: recursive battery safety} leaves the next battery state satisfying $b_s^{t+1}\geq L_s^{t+1}\geq (1-\delta_s^{\max})E_s^{\max}$. 
Therefore, constraint~\eqref{Cons: recursive battery safety} is a sufficient condition for the battery safety constraint in Problem \textbf{P1}.
We incorporate this condition to exclude unsafe actions, as described next.
%

\subsection{Autoregressive Action Generation}
\label{Sec: Autoregressive Task Scheduling Policy}

The autoregressive action generation consists of three steps.
The first step is to arrange the action components in a fixed order.
Second, it constructs a feasibility mask based on the current system state, the battery reserve, and the previously generated components.
Third, it generates the current component from the masked conditional policy and updates the remaining resources accordingly.
The last two steps are repeated until the complete action is generated.
The procedure is detailed as follows.

First, to define the autoregressive factorization, we arrange the action components of each satellite $s$ in slot $t$ in a fixed order.
Specifically, $x_s^t$ is placed first, followed by $\{y_{s,j}^t\}_{j\in\mathcal N_s^t}$ in ascending order of $j$, and then by $\{z_{s,g}^t\}_{g:\,s\in\mathcal S_g^t}$ in ascending order of $g$.
Accordingly, the length of the resulting action sequence is $M_s^t=
1+|\mathcal N_s^t|+
\left|\left\{g\in\mathcal G:s\in\mathcal S_g^t
\right\}\right|$.
Let $a_{s,i}^t$ denote the $i$th component in the ordered action sequence, and let $\mathbf a_{s,<i}^t = (a_{s,1}^t,\ldots,a_{s,i-1}^t)$ denote the action components generated before the $i$th component in $a_s^t$.
%
To inform the actor of the battery reserve required for the safety in the next slot, let $\zeta_s^t$ denote the required battery reserve ratio, given by $\zeta_s^t = L_s^{t+1}/{E_s^{\max}}$. 
The actor is conditioned on $\mathbf o_s^t$ and $\zeta_s^t$.
Accordingly, we denote the decentralized policy of satellite $s$ in slot $t$ by $\pi_\theta(\mathbf a_s^t\mid \mathbf o_s^t, \zeta_s^t)$, where $\theta$ denotes the actor parameters.   It is factorized as
\begin{equation}
\pi_\theta(\mathbf a_s^t\mid \mathbf o_s^t, \zeta_s^t)=
\prod_{i=1}^{M_s^t}
\pi_\theta
\left(a_{s,i}^t \mid \mathbf o_s^t,\zeta_s^t,\mathbf a_{s,<i}^t \right).
\end{equation}
Thus, each component in $\mathbf a_s^t$ is selected according to its (i) observation, (ii) battery reserve ratio and (iii) prior decisions.

Next, we mask infeasible and unsafe components in $\mathbf a_s^t$.
According to constraint~\eqref{Cons: Queue Scheduling}, we have
\begin{equation}
\label{Cons: queue capacity for components}
\sum_{r=1}^{i}a_{s,r}^t \leq q_s^t, \quad \forall s\in\mathcal S,\ t\in\mathcal T,\ i=1,\ldots,M_s^t.
\end{equation}
The computing and link capacity constraints 
further restrict the feasible values of each component in $\mathbf a_s^t$, where we have
\begin{equation}
\label{Cons: link capacity for components}
\begin{cases}
a_{s,i}^tc/\tau\leq f_s^{\max},
& a_{s,i}^t=x_s^t,\\
a_{s,i}^td/\tau\leq R_{s,j}^t,
& a_{s,i}^t=y_{s,j}^t,\\
a_{s,i}^td/\tau\leq R_{s,g}^t,
& a_{s,i}^t=z_{s,g}^t.
\end{cases}
\end{equation}
Moreover, the battery safety constraint~\eqref{Cons: recursive battery safety} excludes unsafe values for each $a_{s,i}^t$. 
Let $\Phi_{s,i}^t$ denote the cumulative energy consumption after the first $i$ action components in $a_s^t$ have been generated, computed according to Eq.~\eqref{EnergyCost}.
Thus, for each satellite $s\in\mathcal{S}$, we have
\begin{equation}
\label{Cons: battery safety for components}
\Phi_{s,i}^t\leq b_s^t+\omega_s^t-L_s^{t+1},
\quad
\forall t\in\mathcal T,\;i=1,\ldots,M_s^t.
\end{equation}
To mitigate the effect of component ordering during action generation, we impose a clipping threshold $\widehat K$ on each action component, i.e., $0\leq a_{s,i}^t\leq\widehat K$.
Let $\mathcal F_{s,i}^t$ denote the set of clipped nonnegative integer values of $a_{s,i}^t$ that satisfy constraints~\eqref{Cons: queue capacity for components}, \eqref{Cons: link capacity for components} and \eqref{Cons: battery safety for components}.
The mask assigns zero probability to all values outside this set and renormalizes the conditional policy over the feasible and safe values.
Specifically, let $\widetilde{\pi}_\theta(a_{s,i}^t\mid o_s^t,\mathbf a_{s,<i}^t)$ denote the masked conditional policy for $a_{s,i}^t$, we have
\begin{equation}
\begin{aligned}
&\widetilde\pi_\theta
\left(a_{s,i}^t\mid\mathbf o_s^t,\zeta_s^t,\mathbf a_{s,<i}^t\right)
\\[-1mm]
&\quad =
\begin{cases}
\displaystyle
\frac{\pi_\theta
\left(a_{s,i}^t\mid \mathbf o_s^t,\zeta_s^t,\mathbf a_{s,<i}^t\right)}
{\sum\limits_{n\in\mathcal F_{s,i}^t}
 \pi_\theta\left(n\mid \mathbf o_s^t,\zeta_s^t,\mathbf a_{s,<i}^t\right)},
& a_{s,i}^t\in\mathcal F_{s,i}^t,\\[3mm]
0,
& a_{s,i}^t\notin\mathcal F_{s,i}^t.
\end{cases}
\end{aligned}
\label{eq:masked_conditional_policy}
\end{equation}

Lastly, we sample each $a_{s,i}^t$ from the masked conditional policy.
The feasible values for the $(i+1)$th component in $\mathbf a_s^t$ is determined based on the sampled values of the first $i$ components.
This procedure is repeated until all $M_s^t$ components have been generated.
The resulting policy for satellite $s$ in slot $t$ is then given by
\begin{equation}
\label{masked policy}
\widetilde\pi_\theta(\mathbf a_s^t\mid\mathbf o_s^t,\zeta_s^t)=
\prod_{i=1}^{M_s^t}
\widetilde\pi_\theta
\left(a_{s,i}^t\mid
\mathbf o_s^t,\zeta_s^t,\mathbf a_{s,<i}^t
\right).
\end{equation}
The joint policy of all satellites is given by 
$\widetilde\pi_\theta(\mathbf a^t\mid\mathbf o^t,\zeta^t)=
\prod_{s\in\mathcal S}
\widetilde\pi_\theta(\mathbf a_s^t\mid\mathbf o_s^t,\zeta_s^t)$.
%

The following theorem shows that the masked autoregressive policy guarantees battery safety over a horizon.

\begin{theorem}
\label{battery safety proof}
If $\widehat E_s^t\leq E_s^t$, $b_s^0\geq L_s^0$, and $L_s^{t+1}+P_s^{\mathrm{base}}\tau\leq E_s^{\max}$ hold for all satellite $s$ and slot $t$, then the masked autoregressive policy guarantees $b_s^{t+1} \geq L_s^{t+1} \geq (1-\delta_s^{\max})E_s^{\max}$.
Consequently, the DoD constraint, namely~\eqref{ES1}, holds throughout horizon $\mathcal T$.
\end{theorem} 

\begin{proof}
We prove by induction on $t$ that the policy guarantees battery safety throughout the given planning horizon.   The initial case follows from $b_s^0\geq L_s^0$.
For the induction step, suppose that $b_s^t\geq L_s^t$. 
To show that $b_s^{t+1}\geq L_s^{t+1}$, we first prove by induction on $i$ that the masked autoregressive policy is well defined for satellite $s$ in slot $t$, i.e., $\mathcal F_{s,i}^t\neq\varnothing$ for all $i\in\{1,\ldots,M_s^t\}$.
For $i=1$, setting $a_{s,1}^t=x_s^t=0$ yields $\Phi_{s,1}^t=P_s^{\mathrm{base}}\tau$ according to Eq.~\eqref{EnergyCost}.
If $b_s^t+E_s^t<E_s^{\max}$, then $\omega_s^t=E_s^t\geq\widehat E_s^t$.
Hence, Eq.~\eqref{Eq: recursive energy reservation} and $b_s^t\geq L_s^t$ give
$b_s^t+\omega_s^t-P_s^{\mathrm{base}}\tau
\geq
L_s^t+\widehat E_s^t-P_s^{\mathrm{base}}\tau 
\geq L_s^{t+1}$.
Otherwise, the battery reaches full capacity, so $b_s^t+\omega_s^t=E_s^{\max}$, and the condition $L_s^{t+1}+P_s^{\mathrm{base}}\tau\leq E_s^{\max}$ gives
$b_s^t+\omega_s^t-P_s^{\mathrm{base}}\tau
=E_s^{\max}-P_s^{\mathrm{base}}\tau 
\geq L_s^{t+1}$.
Thus, $0\in\mathcal F_{s,1}^t$.
For any $i>1$, suppose that $a_{s,r}^t\in\mathcal F_{s,r}^t$ for all $r<i$.
Setting $a_{s,i}^t=0$ preserves constraints~\eqref{Cons: queue capacity for components}, \eqref{Cons: link capacity for components} and \eqref{Cons: battery safety for components}, 
and hence $0\in\mathcal F_{s,i}^t$.
The result follows by induction on $i$.
Since the final component is selected from $\mathcal F_{s,M_s^t}^t$, constraint~\eqref{Cons: battery safety for components} gives
$\Phi_{s,M_s^t}^t\leq
b_s^t+\omega_s^t-L_s^{t+1}$.
Since $\Phi_{s,M_s^t}^t=\Phi_s^t$, we obtain
$b_s^{t+1}= b_s^t+\omega_s^t-\Phi_s^t
\geq L_s^{t+1}$.
Therefore, $b_s^t\geq L_s^t$ holds over the entire horizon.
By Eq.~\eqref{Eq: recursive energy reservation}, we have
$b_s^{t+1}\geq
L_s^{t+1}\geq
L_s^{|\mathcal T|}
=(1-\delta_s^{\max})E_s^{\max}$,
which completes the proof.

\end{proof}

\subsection{CTDE-Based Policy Learning}
%
We train the policy using MAPPO under CTDE paradigm.
Specifically, the centralized critic, parameterized by $\phi$, receives the state $\mathbf{\ell}^t$, 
while each actor generates the action of a satellite based on its observation $\mathbf o_s^t$ and battery reserve ratio $\zeta_s^t$.

The centralized critic $V_\phi(\mathbf{\ell}^t)$ is trained to estimate the state value $V^{\widetilde{\boldsymbol\pi}_\theta}(\mathbf{\ell}^t)$ under the joint policy $\widetilde{\boldsymbol\pi}_\theta$, where 
\begin{equation}
V^{\widetilde{\boldsymbol\pi}_\theta}(\mathbf{\ell}^t)=
\mathbb E_{\widetilde{\boldsymbol\pi}_\theta}
\left[
\left.
\sum_{t'=t}^{|\mathcal T|-1}
\gamma^{t'-t}
\mathcal U(\mathbf{\ell}^{t'},\mathbf a^{t'})
\right|
\mathbf{\ell}^t
\right].
\end{equation}
Let $\theta^{\mathrm{old}}$ denote the actor parameters used to collect the current rollout.  The actor parameters $\theta$ are updated by maximizing the following clipped objective $\mathcal L^{\mathrm{actor}}(\theta)$, which is given by 
\begin{equation}
\begin{aligned}
\mathcal L^{\mathrm{actor}}(\theta)=
\mathbb E_{s,t}
\Big[
&\min
\big(
\frac{\widetilde{\pi}_\theta
\left(\mathbf a_s^t\mid\mathbf o_s^t,\zeta_s^t\right)}{\widetilde{\pi}_{\theta^{\mathrm{old}}}
\left(\mathbf a_s^t\mid\mathbf o_s^t,\zeta_s^t\right)}
\widehat A_t,
\\
&
\operatorname{clip}
\left(
\frac{\widetilde{\pi}_\theta
\left(\mathbf a_s^t\mid\mathbf o_s^t,\zeta_s^t\right)}{\widetilde{\pi}_{\theta^{\mathrm{old}}}
\left(\mathbf a_s^t\mid\mathbf o_s^t,\zeta_s^t\right)},
1-\epsilon,
1+\epsilon
\right)
\widehat A_t
\big)
\Big],
\end{aligned}
\end{equation}
where $\epsilon$ denotes the clipping parameter and $\widehat A_t$ is the advantage estimate computed by generalized advantage estimation (GAE)~\cite{Schulman2016High} using the centralized critic.
%
The critic parameter $\phi$ is optimized by minimizing the value loss $\mathcal L^{\mathrm{critic}}(\phi)$, where
\begin{equation}
\mathcal L^{\mathrm{critic}}(\phi)=
\mathbb E_t
\left[\left(V_\phi(\mathbf{\ell}^t)-
\widehat R_t\right)^2
\right].
\end{equation}
Here, $\widehat R_t$ denotes the bootstrapped return target for the critic.

The run-time complexity of REDS over a horizon can be shown to be
$\mathcal O\left(
|\mathcal S||\mathcal T|
+
\sum_{t\in\mathcal T}
\sum_{s\in\mathcal S}
M_s^t\left(Q_s^{\max}+1\right)
\right)$,
where the two terms correspond to energy reservation and autoregressive action generation, respectively.

\section{Evaluation}\label{EVA}
We obtain general perturbations orbital data from CelesTrak \cite{CelesTrakdata} and calculate satellite positions using SGP4 \cite{SGP4calculation}.
We select satellites from $10$ adjacent orbital planes for training and apply the $+$Grid topology, where each satellite has up to four neighbors: two in the same orbital plane and one in each adjacent plane.
We place $10$ simulated ground servers at fixed coordinates corresponding to ten cities worldwide.
In each slot, each satellite is associated with at most one ground server with the highest SGL transmission rate. 
%
%
%
Following~\cite{6496228}, we use $\eta_{s,j}^{\mathrm{FSO}}=0.175$.
The values of $\vartheta_s$ and $A_j$ are set to $4.8~\mu\mathrm{rad}$ and $3.14\times10^{-2}~\mathrm{m^2}$, respectively \cite{10924779}.
%
The residual radial pointing error $\epsilon_{s,j}^{t}$ follows a Rayleigh distribution with a scale parameter of $0.5~\mu\mathrm{rad}$. 

Each satellite is initialized with five queued tasks.
Task arrivals are derived from Alibaba Cluster Trace v2018~\cite{AlibabaClusterTrace2018}.
We divide the trace into non-overlapping six-hour windows and sample $5\%$ of the recorded task instances. 
At each slot, the sampled tasks are evenly assigned to the satellites.  We use $15$ chronologically disjoint time windows, with seven windows for training, $4$ windows for validation, and $4$ windows for testing.  
Table~\ref{tab:simulation_parameters} lists simulation parameters.
%

%
We implement our experiments in Python 3.11.15 with PyTorch 2.11.0 and CUDA 12.8.
%
REDS, SEDS, and AR-MAPPO are each trained over three independent runs using different random seeds.  Each run performs $500$ policy updates.  
Before each policy update, the current policy is executed over $1440$ slots.  Then, the observations, actions, rewards, and state transitions recorded during these $1440$ slots are used to optimize the actor and critic.  Thus, each training run covers $720000$ slots in total.
The actor encoder consists of two fully connected layers with $128$ units each, followed by an autoregressive decoder with $128$ hidden units.
The centralized critic uses two fully connected layers, each with $128$ units.  Both networks are optimized using Adam. The learning rates for the actor parameter $\theta$ and critic parameter $\phi$ are $10^{-4}$ and $3\times10^{-4}$, respectively.
We set the discount factor $\gamma$ to $0.99$, the GAE parameter $\lambda$ to $0.95$, and the policy clipping parameter $\epsilon$ to $0.2$.  
Validation is performed every $10$ policy updates.  For testing, we use the checkpoint obtained after the final update.

\begin{table}[htbp]
\caption{Principal Simulation Parameters}
\label{tab:simulation_parameters}
\centering
\scriptsize
\setlength{\tabcolsep}{3pt}
\renewcommand{\arraystretch}{1.05}

\begin{tabular*}{\linewidth}{
@{\extracolsep{\fill}}
p{0.13\linewidth}
p{0.29\linewidth}
p{0.13\linewidth}
p{0.29\linewidth}
@{}
}
\hline\hline
\textbf{Parameter} & \textbf{Value}
& \textbf{Parameter} & \textbf{Value} \\
\hline

$\tau$
& $10$~s~\cite{11269865}
& $d$
& $1$~MB~\cite{10440193} \\

$c$
& $3$~Gcycles~\cite{10440193}
& $K_s^{\max}$
& $25$ tasks \\

$Q_s^{\max}$
& $80$ tasks
& $f_s^{\max}$
& $5$~GHz \\

$\theta^{\min}$
& $10^\circ$~\cite{3gpp_tr_38821}
& $P^{\mathrm{ISL}}$
& $0.5$~W~\cite{10924779} \\

$B^{\mathrm{ISL}}$
& $10$~GHz~\cite{10924779}
& $\vartheta_s$
& $4.8~\mu\mathrm{rad}$ \\

$A_j$
& $3.14\times10^{-2}$~m$^2$
& $\eta_{s,j}^{\mathrm{FSO}}$
& $0.175$ \\

$\varrho_j$
& $0.5$~A/W~\cite{10924779}
& $\sigma_j^2$
& $10^{-12}$~A$^2$~\cite{10924779} \\

$P^{\mathrm{SGL}}$
& $16$~W~\cite{10621268}
& $B^{\mathrm{SGL}}$
& $20$~MHz~\cite{satellite_assisted_6g} \\

$f^{\mathrm{SGL}}$
& $20$~GHz~\cite{satellite_assisted_6g}
& $G_s^{\mathrm{tx}}$
& $30.5$~dBi~\cite{3gpp_tr_38821} \\

$G_g^{\mathrm{rx}}$
& $39.7$~dBi~\cite{3gpp_tr_38821}
& $N_0$
& $-174$~dBm/Hz \\

$E_s^{\max}$
& $216$~kJ~\cite{10621268}
& $P_s^t$
& $120$~W~\cite{10621268} \\

$P_s^{\mathrm{base}}$
& $4$~W~\cite{10621268}
& $\kappa_s$
& $10^{-27}$~\cite{9268953} \\

$\xi_{s,g}^{\mathrm{SGL},t}$
& $1$
& $\delta_s^{\max}$
& $0.25$ \\

\hline
\end{tabular*}
\end{table}


%
We compare REDS against the following baselines:
%
(i) \textbf{SEDS}: SEDS replaces the safety mask in constraint~\eqref{Cons: battery safety for components} with a mask based on constraint~\eqref{ES1} during autoregressive action generation, thereby enforcing battery safety only in the current slot;
%
(ii) \textbf{AR-MAPPO}: AR-MAPPO removes the battery safety mask of REDS and thus does not explicitly enforce battery safety.
%
(iii) \textbf{LY-GRE}: This distributed online method applies Lyapunov optimization to transform the long-term scheduling problem into a per-slot drift-plus-penalty minimization problem that balances task completion against queue backlog. In each slot, each satellite constructs a local subproblem using its own state and the current queue lengths of neighboring satellites. It greedily assigns tasks to the feasible scheduling modes that yield the largest reduction in the minimization objective, subject to the same energy reservation mechanism as REDS;
(iv) \textbf{CFEG}: %
It is a distributed greedy method, where each satellite identifies the actions that process the maximum tasks in the current slot. 
It then selects the one with the lowest energy consumption;
%
%
%
(v) \textbf{RANDOM}: Each satellite randomly generates and schedules tasks. 
%


%
\begin{figure}[!t]
\centering
%
\subfloat[Task completion ratio.]
{
    \includegraphics[
        width=0.47\columnwidth
    ]
    {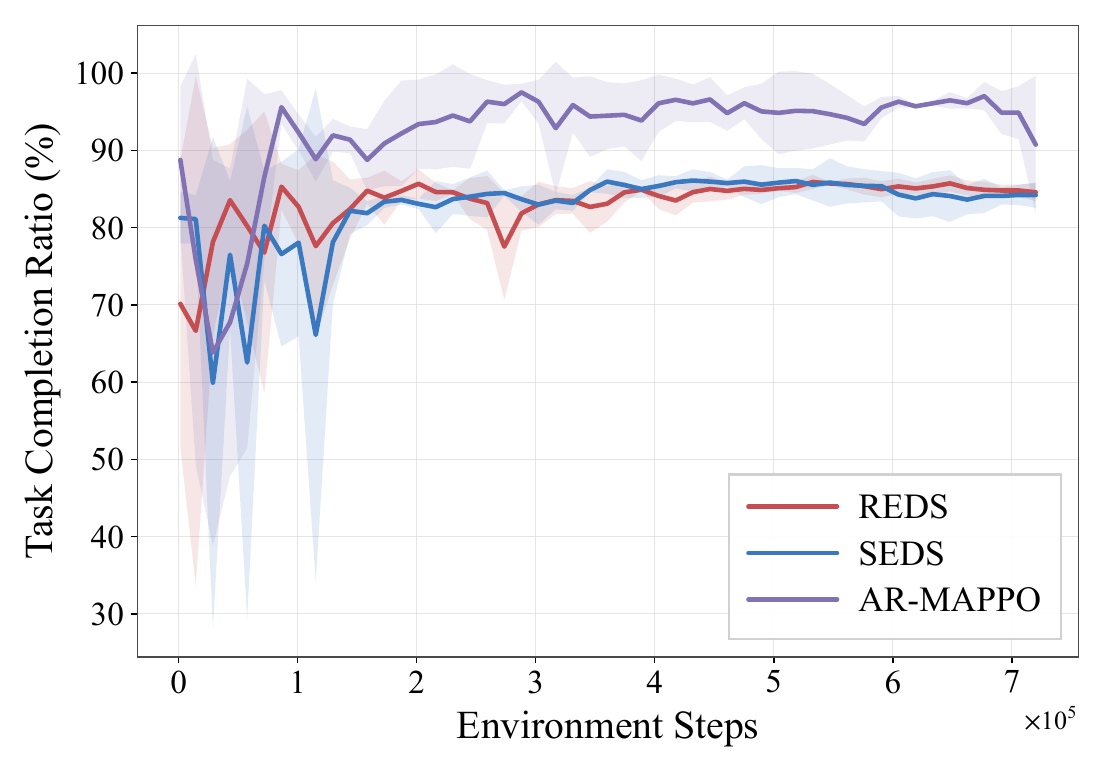}
    \label{fig:learning_completion}
}
\hfill
\subfloat[DoD violation ratio.]
{
    \includegraphics[
        width=0.47\columnwidth
    ]
    {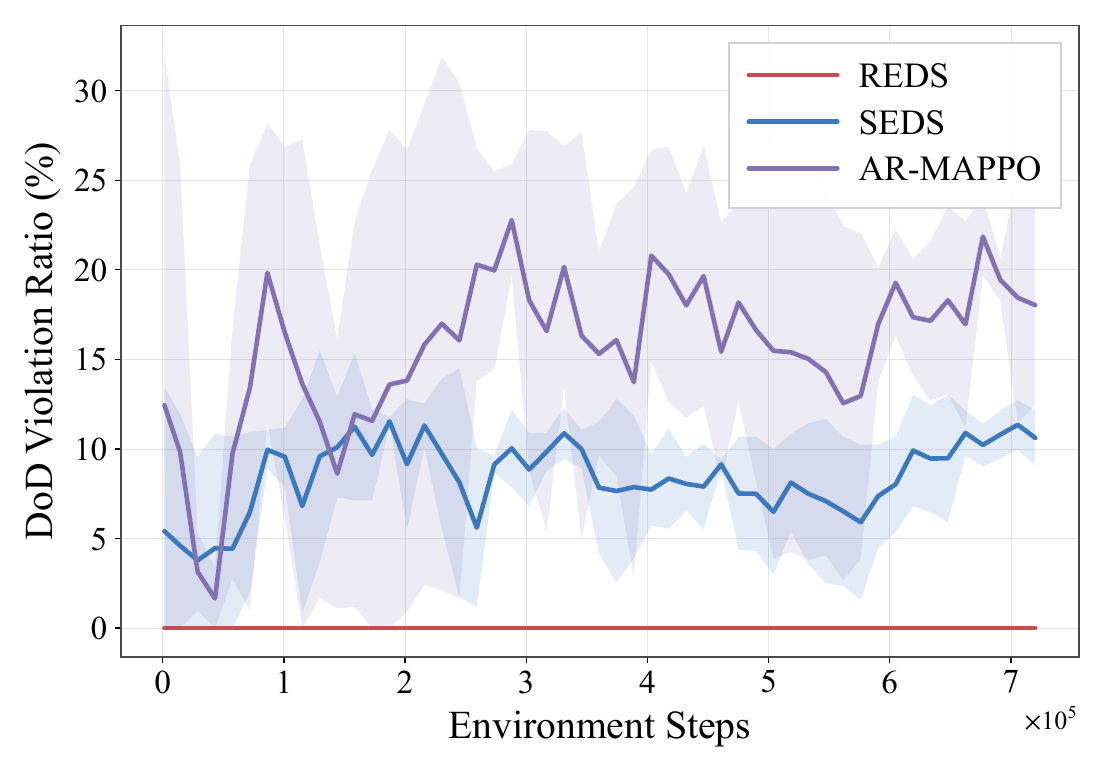}
    \label{fig:learning_unsafe}
}
\caption{Validation learning curves of REDS, SEDS and AR-MAPPO. One environment step corresponds to one slot.
The curves show the mean over seeds, and the shaded regions show the corresponding standard deviation.}
\label{fig:learning_behavior}

\vspace{0.8em}

\includegraphics[
    width=\columnwidth
]
{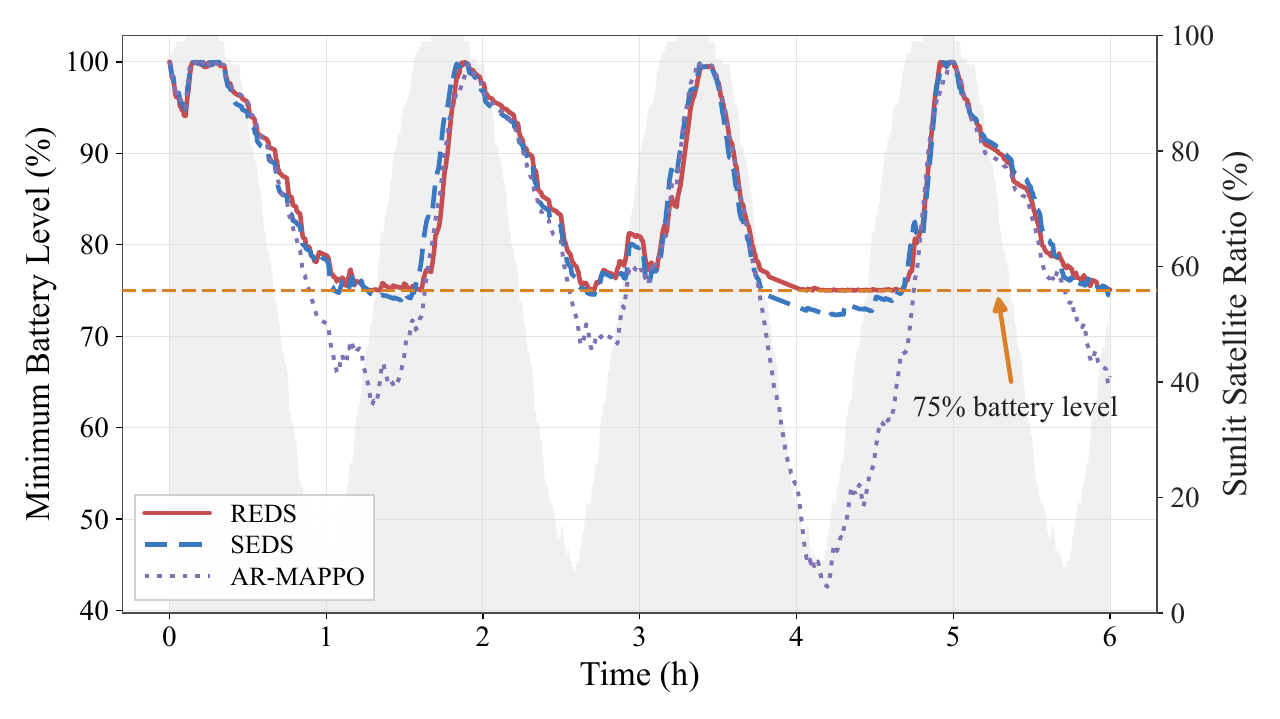}
\caption{Minimum battery level across the constellation under varying orbital illumination conditions. The shaded area indicates the sunlit satellite ratio.}
\label{fig:orbital_behavior}

\end{figure}

\begin{figure*}[t] 
\centering

\includegraphics[
    width=0.48\textwidth
]
{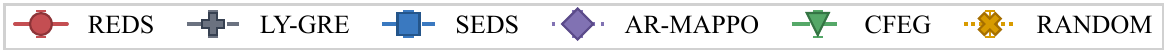}

\vspace{-0.6em}

\subfloat[Task arrival rate multiplier.]
{
    \includegraphics[
        width=0.235\textwidth
    ]
    {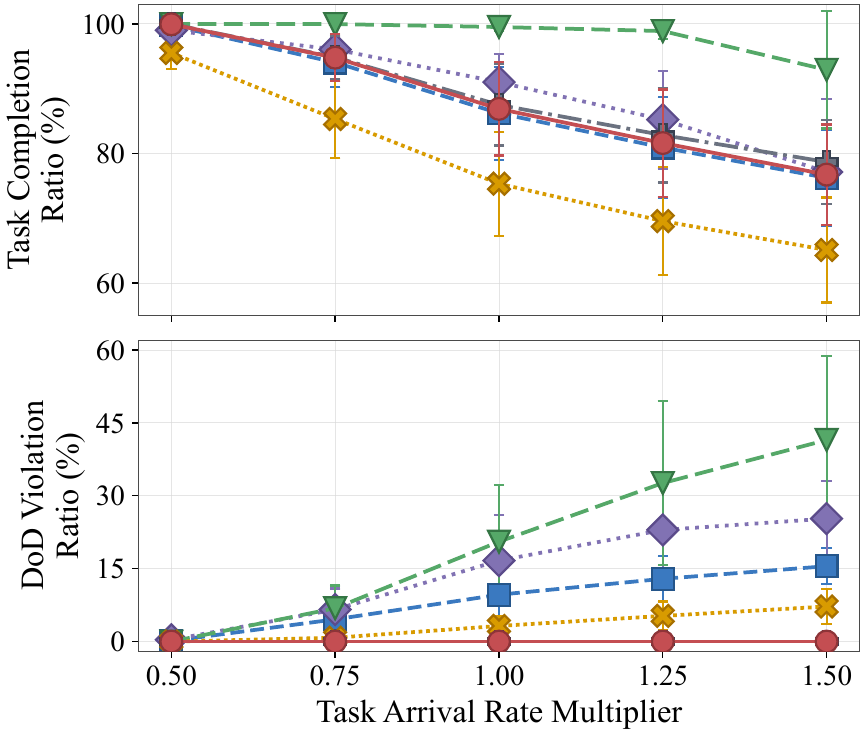}
    \label{fig:robustness_workload_new}
}
\hfill
\subfloat[Satellite CPU capacity.]
{
    \includegraphics[
        width=0.235\textwidth
    ]
    {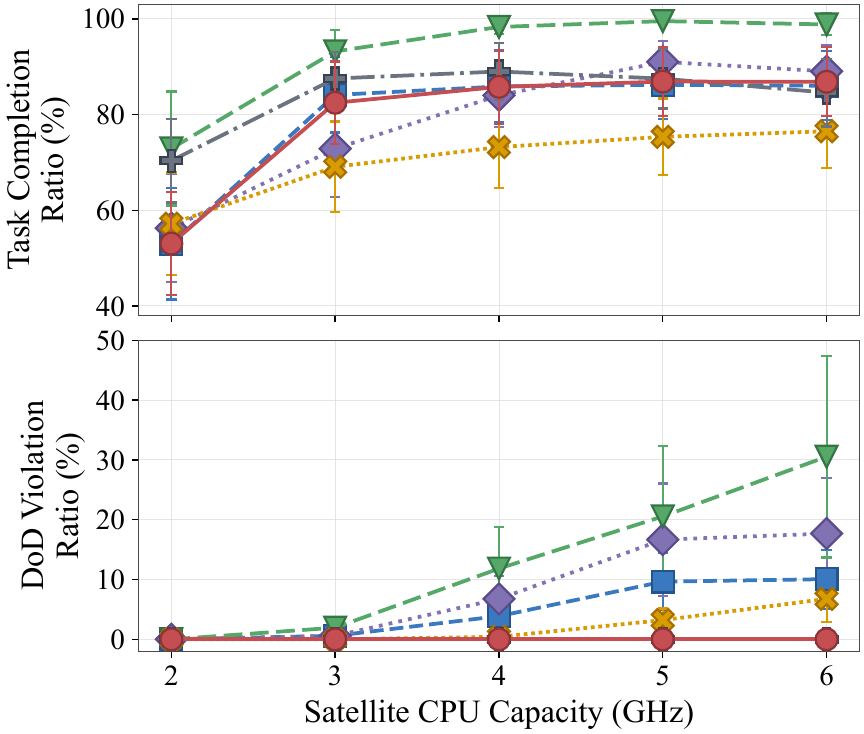}
    \label{fig:robustness_cpu_capacity_new}
}
\hfill
\subfloat[Baseline onboard power.]
{
    \includegraphics[
        width=0.235\textwidth
    ]
    {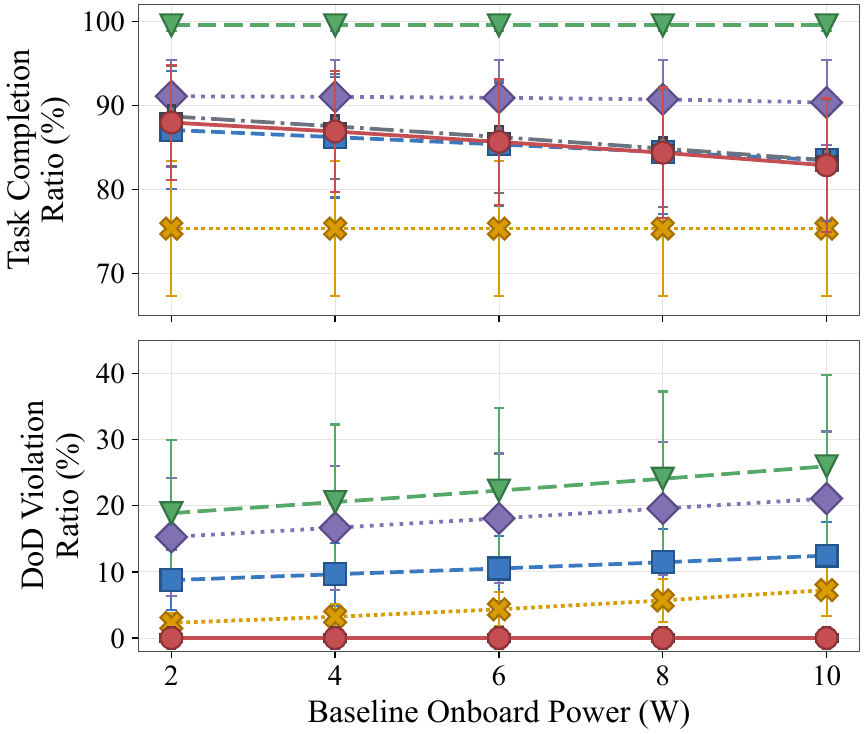}
    \label{fig:robustness_baseline_power_new}
}
\hfill
\subfloat[Eclipse extension.]
{
    \includegraphics[
        width=0.235\textwidth
    ]
    {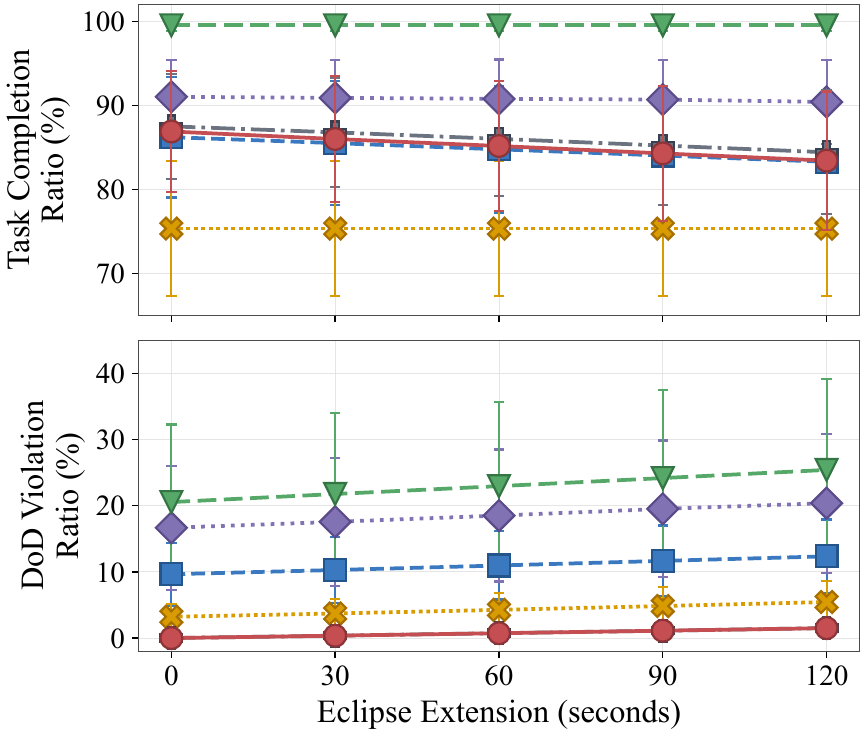}
    \label{fig:robustness_eclipse_extension_new}
}

\caption{Robustness under varying operating conditions.
In (d), each realized eclipse starts earlier and ends later by the amount shown on the horizontal axis.}
\label{fig:robustness}
\end{figure*}

\begin{figure*}[!t]
\centering 

\includegraphics[
    width=0.46\textwidth
]
{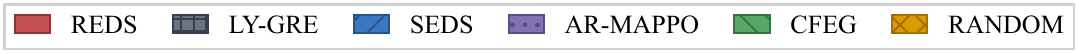}

\vspace{-0.6em}

\subfloat[Task completion ratio.]
{%
    \includegraphics[
        width=0.31\textwidth
    ]
    {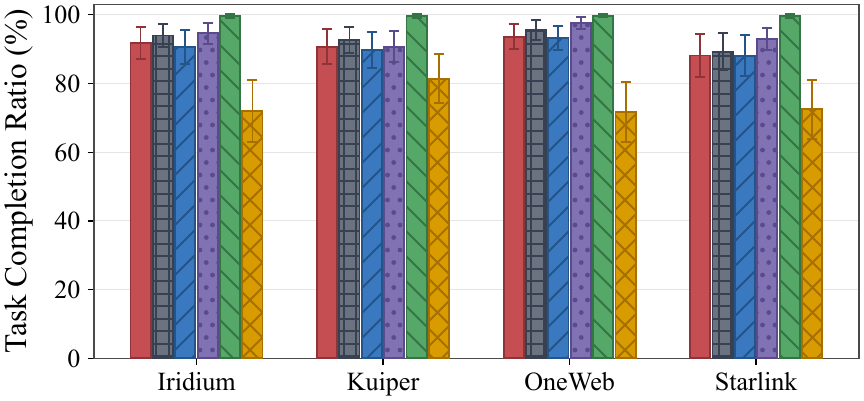}
    \label{fig:cross_constellation_completion}
}%
\hfill
\subfloat[DoD violation ratio.]
{%
    \includegraphics[
        width=0.31\textwidth
    ]
    {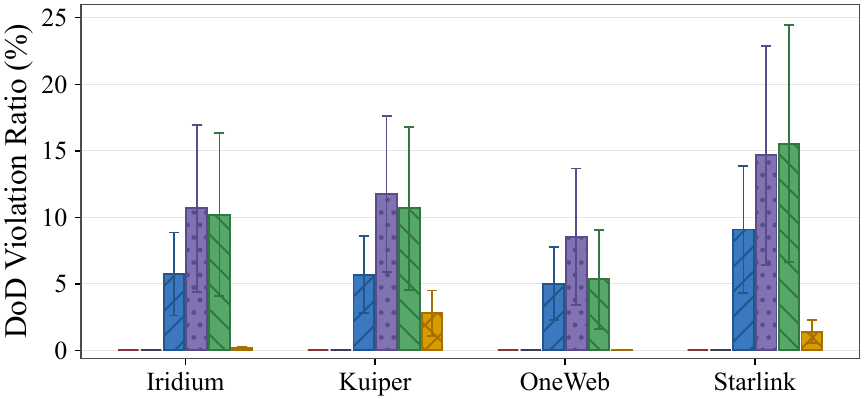}
    \label{fig:cross_constellation_dod}
}%
\hfill
\subfloat[Maximum DoD.]
{%
    \includegraphics[
        width=0.31\textwidth
    ]
    {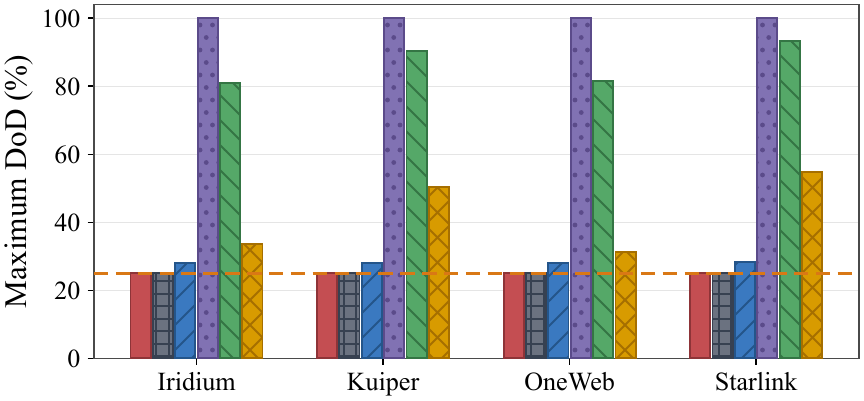}
    \label{fig:cross_constellation_maximum_dod}
}%

\caption{Cross-constellation generalization performance.
The dashed line in (c) denotes the maximum allowable DoD of $25\%$. 
}
\label{fig:cross_constellation}
\end{figure*}

%
\subsection{Results}
Each simulation horizon spans six hours, i.e., $2160$ slots.  
We aim to answer the following questions: (i) Can REDS learn a stable scheduling policy that achieves high task completion while enforcing battery safety?
(ii) Does the learned policy remain effective under varied operating conditions?
(iii) Can the learned policy generalize to new constellations?
We address the above questions in turn below.

\subsubsection{Learning Performance}
We first compare the learning performance of REDS, SEDS, and AR-MAPPO in the 100-satellite scenario. 
Fig.~\ref{fig:learning_behavior} shows the task completion and DoD violation ratios versus environment steps.
The task completion ratio is the fraction of tasks completed, while the DoD violation ratio is the fraction of satellites exceeding the DoD limit across all time slots. 
As shown in Fig.~\ref{fig:learning_behavior}, REDS and SEDS stabilize at task completion ratios of approximately $85\%$, whereas AR-MAPPO reaches around $95\%$. 
However, AR-MAPPO has more persistent DoD violations.  Specifically, after the task completion ratios have stabilized, the DoD violation ratio of AR-MAPPO remains at approximately $15\%$--$22\%$, compared with $8\%$--$12\%$ for SEDS.  In contrast, REDS maintains zero DoD violations at all validation points throughout the training while achieving a task completion ratios comparable to that of SEDS.
This is because of the different masking rules applied during autoregressive action generation.  
SEDS masks actions based only on battery safety in the current slot, while AR-MAPPO does not consider battery safety during action generation.
In contrast, REDS reserves energy according to the predicted solar energy, preventing current scheduling decisions from consuming the energy required for safe operation in subsequent slots.
Thus, REDS eliminates DoD violations that remain under slotwise safety condition without loss in scheduling performance.

Next, we study battery safety under varying orbital illumination, 
where we consider a six-hour orbital window.
Fig.~\ref{fig:orbital_behavior} shows the minimum normalized battery energy across all satellites in each slot during this window.  REDS maintains the minimum normalized battery energy at or above $75\%$ throughout the window.   SEDS follows a similar trajectory under favorable illumination, but falls slightly below the threshold when the sunlit satellite ratio decreases.  AR-MAPPO incurs substantially deeper discharge, with the minimum battery level falling to approximately $43\%$ during the low-illumination period around the fourth hour.  This is because the slotwise mask of SEDS does not reserve energy for eclipse periods, while AR-MAPPO focuses only on task completion.
%

\subsubsection{Robustness}
We next compare all benchmarks with REDS under varied operating environment.


%
\textbf{Task arrival rate}:
As shown in Fig.~\ref{fig:robustness_workload_new}, increasing the task arrival rate reduces the task completion ratios of all methods.   
When the multiplier increases from $0.5$ to $1.5$, the completion ratios of REDS and LY-GRE decrease from approximately $99\%$ to $77\%$ and $79\%$, respectively.
Neither method incurs a DoD violation.
This is because the energy reservation mechanism adopted in REDS and LY-GRE preserves energy for future operation.
In contrast, at the highest workload, the violation ratios of SEDS, AR-MAPPO, and CFEG reach approximately $15\%$, $26\%$, and $44\%$, respectively.  
\textbf{Satellite CPU capacity}:
Fig.~\ref{fig:robustness_cpu_capacity_new} shows the impact of satellite CPU capacity on task completion and DoD safety.
%
The task completion ratio of REDS rises from approximately $55\%$ at $2$~GHz to $87\%$ at $6$~GHz and remains close to that of SEDS.
%
LY-GRE achieves approximately $70\%$ at $2$ GHz and peaks at $89\%$ at $3$ GHz, but decreases to around $84\%$ at $6$ GHz.
The decline results from LY-GRE greedily scheduling more local tasks at higher CPU capacities. Its energy consumption increases quadratically with CPU frequency, leaving less energy for subsequent slots.
At $6$~GHz, SEDS, AR-MAPPO, and CFEG incur DoD violation ratios of approximately $10\%$, $18\%$, and $31\%$, respectively.  
In contrast, REDS and LY-GRE maintain zero DoD violations across all tested CPU capacities.
%

%
\textbf{Baseline onboard power}:
Fig.~\ref{fig:robustness_baseline_power_new} examines the effect of baseline onboard power for the performance of each method.  
As the power increases from $2$ to $10$ W, the completion ratios of REDS and LY-GRE decrease from $88\%$ to $83\%$ and from $89\%$ to $83\%$, respectively, because less energy remains available for task computation and transmission.
Both methods incur no DoD violations, whereas the DoD violation ratios of SEDS, AR-MAPPO, and CFEG increase with baseline power.

\textbf{Eclipse extension}:
Fig.~\ref{fig:robustness_eclipse_extension_new} evaluates robustness to illumination prediction errors.
The imposed eclipse extension makes the realized solar energy lower than prediction, thereby violating the condition $\widehat E_s^t \leq E_s^t$ in Theorem~\ref{battery safety proof}.
We can observe that longer eclipse periods have only a limited effect on task completion. 
At an eclipse extension of $120$~s, the DoD violation ratios of REDS and LY-GRE remain approximately $1\%$, substantially lower than other benchmarks.
This indicates that the energy reservation mechanism provides robustness against moderate illumination prediction errors.

%

\subsubsection{Cross-Constellation Generalization}

We study the generalization ability of REDS across real-wold constellations with different sizes and orbital configurations.
Specifically, we use 
(i) $66$ Iridium NEXT satellites from $6$ orbital planes at an inclination of $86.4^\circ$ and an altitude of around $780$ km;
(ii) 167 Kuiper satellites in the $51.9^\circ$ shell at an altitude of around $630$ km;
(iii) $600$ OneWeb satellites, with $50$ satellites selected from each of $12$ orbital planes at an inclination of $87.9^\circ$ and an altitude of around $1200$ km; and
(iv) $10000$ Starlink satellites across major inclination bands of $43^\circ$, $53.2^\circ$, $70^\circ$, and $97.3^\circ$, with altitudes of $356$--$578$ km.
We keep satellite hardware, communication, and ground server settings unchanged.

Fig.~\ref{fig:cross_constellation} compares all methods across the four constellations in terms of task completion and battery safety.
As shown in Fig.~\ref{fig:cross_constellation_completion}, REDS achieves task completion ratios from $88\%$ to $94\%$, while LY-GRE achieves ratios from $89\%$ to $96\%$.
%
Meanwhile, Figs.~\ref{fig:cross_constellation_dod} and~\ref{fig:cross_constellation_maximum_dod} show that neither method incurs DoD violations and that the maximum DoD across all satellites and slots does not exceed the threshold.
%


Finally, we compare REDS with LY-GRE.
On average, REDS completes approximately $98\%$ as many tasks as LY-GRE.
Both methods exhibit no hard per-slot DoD violations if conditions in Theorem~\ref{battery safety proof} hold. 
%
However, unlike LY-GRE, REDS does not require synchronized and up-to-date queue states from neighboring satellites for drift-plus-penalty formulation and minimization.
Instead, each satellite can make decisions using only locally available information after centralized training.
Hence, REDS achieves comparable task completion under the same battery-safety requirement without relying on timely neighboring queue information.
\section{Conclusion}\label{CONC}

This paper has studied distributed task scheduling in solar-powered LEO satellite networks under dynamic connectivity and hard per-slot DoD requirement. 
We developed REDS, a safe MARL framework that combines energy reservation, autoregressive action generation, and CTDE-based policy learning. 
The simulations, which are based on realistic satellite orbits, demonstrate satellites using REDS adhere strictly to hard DoD limit in each time slot, and achieve competitive task-completion performance across different workloads, energy conditions, and constellation configurations. 
Advantageously, REDS achieves performance comparable to LY-GRE without requiring synchronized and up-to-date queue states from neighboring satellites before each scheduling decision.

\bibliographystyle{IEEEtran}
\bibliography{r.bib}

\end{document}